\documentclass{article}
\usepackage{graphicx} 
\usepackage{braket} 
\usepackage{amsmath} 
\usepackage{cite} 

\title{Quantum Trust}
\author{Tad Hogg\thanks{Institute for Molecular Manufacturing, Palo Alto, CA, USA} 
\and 
Bernardo A. Huberman\thanks{RISE - Research Institutes of Sweden, Stockholm, Sweden}}

\begin{document}
\maketitle

\begin{abstract}
  Social interactions ensure trust through signals and mechanisms such as escrows, contracts, voting protocols, and encrypted messages. Unfortunately, information disclosed during these interactions remains retrievable due to leaked keys, dishonest participants, or being hacked by clever algorithms or quantum computers. To improve trust in such situations, we introduce quantum mechanisms that permanently destroy the intermediate information used to determine the outcomes. We provide detailed protocols for simple cases to illustrate this idea and describe applications in areas of economics and political science.  
\end{abstract}

\section{Trust and Information Erasure}\label{sect:trust}

Trust is an essential enabler of social interactions. Central to the economy, politics and interpersonal interactions, trust underlies most of the collective actions of groups of individuals and societies~\cite{fukuyama95}. Methods for establishing trust include elections, legal contracts, and financial transactions. Due to the importance of trust, several mechanisms have been created to ensure the beneficial aspects of trust and the security of its enforcement.

In some cases, the availability of relevant information is a key ingredient for generating trust. As examples, keeping company financial transactions for later audits improves the trust of shareholders in managers, saving ballots after counting them allows recounting votes if disputed, and recording contracts so they can be reviewed in court can deter collusion, e.g., merchants setting prices to their advantage at the expense of customers~\cite{smith76}.

In many cases, achieving efficient and acceptable outcomes relies on people acting based on their own private information which, if revealed, could be harmful to them. Examples include internal company plans or whistleblowers reporting suspected activity. In such cases, if participants believe that their private information may be revealed, they could hide or misrepresent their information to limit the penalties they would incur if it is revealed.

This change in participant behavior can reduce the effectiveness of the group decision, and in extreme cases might even prevent the group from working together, e.g., people choosing not to participate in an auction, vote, or negotiation that could otherwise be advantageous to all parties.
An example is voting, where people may alter their vote if they worry someone will find out how they voted and, possibly, penalize them. There can also be repercussions of these altered behaviors on society more broadly, e.g., due to less efficient capital allocation when potential deals do not happen or occur on less productive terms.

In this paper, we focus on situations where the revelation of ancillary information transmitted during social interactions can be detrimental to participants. Consequently, fear of such revelation, even if delayed, leads participants to change their behavior or avoid participating. These behavioral changes lead to less effective outcomes that don't make full use of participants’ private information.

Such situations are often handled by trusted intermediaries who collect the participants’ information and promise to only reveal the final result but not any ancillary information beyond that. However, such commitments may not always be honored. For example, government orders, legal audits, accidental disclosure or malicious hacking can reveal that information, regardless of how securely it was stored. This limited trust of the intermediaries can cause participants to alter their behavior to the extent they believe their information might be revealed in spite of the promise to keep it secret.

To avoid this problem, ideally all ancillary information should permanently disappear after the transaction, so that even the intermediary has neither knowledge of it nor any way to retrieve it. Since the intermediary combined the ancillary information to determine the outcome, it may seem that this possible leakage and ensuing mistrust is unavoidable. Existing mechanisms like discretion, attorney-client privilege and escrow can ensure much of the required privacy, but the information could still be leaked intentionally or by accident. Moreover, digital technologies, such as homomorphic encryption~\cite{acar18}, allow the parties to send their information to the intermediary in an encrypted form in such a way that the intermediary can evaluate the combined outcome without ever learning the information. However, cryptographic methods are subject to accidental or intentional release of the keys used to hide the information. Thus, none of these mechanisms provide the required privacy.

This paper presents a more robust solution to this quandary through the use of quantum technologies. These mechanisms rely on encoding information in quantum states which are fragile and collapse when measured. Thus these states can be used to reveal the desired outcome via measurement while simultaneously erasing other information used to obtain that outcome.
Example applications include determining the largest value among a group of people - useful for deciding whether an auction or negotiation is worth considering, negotiations among parties reluctant to reveal their full positions, votes in an election, and auctions, among others.

The protocols we describe illustrate how information and operations can be distributed among participants. We show how quantum mechanisms can protect participants’ information, while focusing on simplicity rather than efficiency or ease of implementation.
These quantum mechanisms are not just theoretical speculations. Ongoing developments in hardware for manipulating and sharing quantum states provide the basis for quantum information processing, an active and rapidly improving field which shows promise for the practical implementation of quantum trust mechanisms: see, for example,~\cite{kremer14,dolphin23}.

In what follows, we first discuss the ingredients from quantum mechanics that enable quantum trust generators. We then present several economic and political applications that could benefit from them, and conclude with an overview of approaches, both theoretical and experimental, for evaluating situations where this increased trust can be useful.

\section{Quantum Trust Generators}\label{sect:quantum trust}

In the scenarios we consider, people have private information they wish to use to find a joint outcome for the group without revealing that private information beyond what can be inferred from the outcome. To do so, the people use their information within a quantum mechanism that evaluates the joint function in a quantum state. After the quantum evaluation completes, measuring that state gives the joint outcome. And the measurement collapses the state, thereby erasing the possibility of reversing the computation to identify the private information inputs. This section describes the quantum properties used in these mechanisms and how they distribute information among participants.

\subsection{Ingredients of Quantum Mechanisms}\label{sect:ingredients}
The quantum protocols we describe make use of superposition, measurement, entanglement and operations on quantum states. This section gives an overview of these properties.

\subsubsection{Superposition}
A quantum system's state is represented as a vector in a mathematical space called a Hilbert space. The simplest case is a system with two distinct measurable states, e.g., an electron's spin or a photon's polarization. Such two-outcome quantum systems are called qubits, in analogy to bits in a conventional computer whose values 0 or 1 correspond, for example, to two distinct voltage levels in a circuit. For a qubit, the Hilbert space for its state vector is 2-dimensional, spanned by two special vectors called the basis states, i.e.,
$\ket{0}= (1,0)$, $\ket{1}=(0,1)$.
These correspond to definite classical outcomes, such as spin-up and spin-down, which one can measure. A general state of a qubit is a linear combination of basis vectors:
\begin{equation}
\ket{\psi}=a_0\ket{0} + a_1\ket{1} \label{eq:qubit superposition}
\end{equation}
where $a_0$ and $a_1$ are complex numbers whose squared magnitudes sum to 1, $|a_0
|^2 + |a_1|^2 = 1$.

Such state vectors are said to be in a \textit{superposition}. It is nothing more mysterious than a vector pointing in a direction that is not purely along one axis or the other of a reference coordinate system, the same way $(1,1)$ in ordinary 2D space is not purely along the $x$-axis or $y$-axis, but a combination of both.

At a macroscopic scale, a coin is either heads or tails; even before you look at it, the coin has a definite state, but one just doesn’t know what it is yet. Quantum superposition is fundamentally different: a quantum system (such as an electron or photon) can exist in a combination of multiple states simultaneously. This isn't a reflection of our ignorance but a real physical property of the system.

Quantum states generalize to higher-dimensional systems, in which case the superpositions are combinations of all basis elements of the higher-dimensional space.

\subsubsection{Measurement}
Quantum systems have a distinct, irreversible type of operation: measurement. The act of measurement forces the system to ``pick'' one specific outcome (the so-called \textit{collapse}), and which outcome you get is random, weighted by the probabilities the superposition encodes. Specifically, the probability of a particular outcome is the squared magnitude of its associated amplitude in the superposition. Before measurement, asking ``which one is it really?'' isn't just unanswerable; the question does not have a well-defined answer at all.

To understand the meaning of state collapse, consider a source of photons in the center of a circle whose diameter can be arbitrarily large, say that of the solar system. On the perimeter of this circle there are a number of detectors. When a single photon is emitted its wave function spreads uniformly until it reaches the detectors placed on the edge of this circle. Classically, one would expect that each detector will detect a weak signal corresponding to the energy of that portion of the wave reaching it. And yet the outcome is very different from that expectation. As a first detector senses the photon, the whole spread out wave collapses \textit{instantaneously} into it, and no other detector registers anything at all. We say that the photon was in a superposition of positions at all the detectors before its detection and it collapsed into a particle-like object -- the photon -- as it entered the detector.

An illustrative scenario of this detection is viewing a light source as it moves farther away. The light becomes gradually fainter until our eyes no longer see it. But if our eyes were sensitive enough to detect single photons, at some point we would see the light stop getting fainter and instead flicker – each flash appearing just as bright, but less often as the light gets farther away. Those flashes are the photons whose wave function collapses in the eye rather than anywhere else~\cite[p. 35ff]{deutsch97}.

Thus, a measurement collapses a superposition to give a definite outcome, which irreversibly eliminates the information contained in the amplitudes of the superposition. This is the key property used for the quantum trust mechanisms discussed in this paper.
For example, measuring the quantum state of a qubit described by Eq.~\ref{eq:qubit superposition}, gives either $\ket{0}$ or $\ket{1}$, randomly determined with probabilities $|a_0|^2$ and $|a_1|^2$, respectively. Importantly, the amplitudes cannot be directly measured, and the superposition goes away when measured, as explained in the above discussion of state collapse.

One might think that a way around this information destruction is to make many copies of the superposition before measuring it. Measuring each copy would allow statistical estimates of the amplitudes, since the probability of getting each outcome is the squared magnitude of its amplitude.
However, it is impossible to reliably make a copy of an unknown state. This ``no cloning'' theorem~\cite{wootters82} prevents retrieving additional information from a superposition by creating and measuring multiple copies.

\subsubsection{Entanglement}
Quantum states can exhibit the phenomenon of entanglement, which will be useful in the trust mechanisms we describe. Entanglement describes a situation where a number of quantum particles (photons, electrons, etc) are in superposition such that a measurement of one of the particles allows accurate prediction of the outcome of those measurements if and when performed on the other particles. This occurs even if the particles are separated from each other by very large distances. It is as if when quantum dice are rolled by separate observers, the outcome of the one seen by one observer can reveal the outcome of the remote one. 

A key point of entangled states is that the particles genuinely don't have definite individual properties before measurement, but they exist in a joint, shared superposition. When one measures one particle and it collapses into a specific state, the other particle's state becomes correlated instantly, no matter the distance. This doesn't allow one to send information faster than light, because the outcome of the measurement is still random; one can't control what is revealed, so it can't be used to signal anything. One only sees the correlation when the result is later compared with whoever has the other particle.

Entanglement allows quantum systems, such as quantum dice, to exhibit stronger correlations~\cite{bell64} than is classically possible. In the classical case, the rolls may not be known but have definite outcomes. By contrast, in the quantum case the dice are in a superposition of possible outcomes which don’t become definite until a measurement collapses that superposition.

A more technical way of describing entanglement is that the particles’ superposition cannot be written as a product of single-particle superpositions. For example, a general two-qubit state is:
\begin{equation*}
\ket{\psi} = a\ket{00} + b\ket{01} + c\ket{10} + d\ket{11}
\end{equation*}
For some choices of amplitudes, this can be written as the product of two one-qubit superpositions, e.g.,$\frac{1}{2}(\ket{00} + \ket{01} + \ket{10} + \ket{11})$ is the product of $\frac{1}{\sqrt{2}}(\ket{0} + \ket{1})$ and $\frac{1}{\sqrt{2}}(\ket{0} + \ket{1})$. In such product states, the two qubits are independent of each other.
In general, however, superpositions cannot be written as a product of two separate single qubit vectors. This fact defines entanglement.

An example of an entangled 2-qubit state is $\frac{1}{\sqrt{2}}(\ket{00} + \ket{11})$. In this case, if we measure the first qubit, and get, say, 0, we know the second qubit will definitely be measured to be 0, even if the qubits are separated at such a great distance that not even light can travel fast enough to signal the result of measuring one qubit to that of the other before it is measured.

When entanglement involves two particles, we say they are pairwise entangled. With more particles, it is called higher-order entanglement.

\subsubsection{Computation}
Superpositions can be modified, i.e., their amplitudes changed, in response to forces acting on the system, such as electric fields. The forces acting to change superpositions are called quantum operators. These operations are linear, i.e., an operation on a superposition is the sum of operations on each part of the superposition. The operators preserve the sum of the squared magnitudes of the amplitudes, so that the total probability of observation is unity. Such operators correspond to multiplying the vector of amplitudes by a unitary matrix to produce a new vector of amplitudes. This matrix multiplication creates amplitudes of a new superposition from weighted sums of the original superposition's amplitudes.
The ability to operate on superpositions allows quantum systems to operate on all possible outcomes simultaneously in superposition, which is called quantum parallelism.

A qubit is the quantum analog of a bit in a classical computer: a variable that can take on one of two values, conventionally denoted by 0 and 1. Bits form the basis of digital computers and are manipulated by logic gates, such as NOT and AND, to combine into more complex operations.
Qubits similarly have two basic states, denoted by $\ket{0}$ and $\ket{1}$, but in addition they can be in superpositions of those, as in Eq.~\ref{eq:qubit superposition}

A quantum logic gate acts on a quantum state to produce another state, corresponding to a change in the amplitudes. For example, the NOT gate which switches a classical bit from 0 to 1 and vice versa, extends to qubits by switching $\ket{0}$ and $\ket{1}$.
Quantum gates act on a superposition in a single operation, e.g., applying NOT to $a_0\ket{0} + a_1\ket{1}$
gives $a_0\ket{1} + a_1\ket{0}$, which corresponds to swapping the amplitudes $a_0$ and $a_1$.
A full computation consists of gates operating on outputs of previous gates in a specific sequence.

These quantum operations are reversible: applying an operator whose matrix is the inverse of that of the original operator restores the original superposition. This means that from the final superposition of a computation, before measurement, running the computation backward recovers the input exactly. Although quantum operations are reversible, the computation nevertheless moves forward to produce a final state that can be measured. Reversibility implies that information is not destroyed in a quantum computer until a measurement collapses its state.

This reversibility contrasts with gates used in classical computers, such as an AND gate, whose output does not always uniquely determine its input so it cannot be reversed. The restriction to using reversible gates means many common classical algorithms, which are not reversible, cannot be directly implemented on quantum states. Instead we must use reversible algorithms~\cite{feynman96}. This is less of a limitation than it might seem: irreversible algorithms can be made reversible by maintaining information through the provision of extra bits. These extra bits (called ancilla bits) maintain reversibility by not discarding information. Reversibility is gaining increasing attention even for classical computing because of its potential to greatly improve energy efficiency~\cite{frank17}.

\subsection{Protocols for Quantum Trust}\label{sect:protocols}

\begin{figure}
    \centering
    \includegraphics[width=0.4\linewidth]{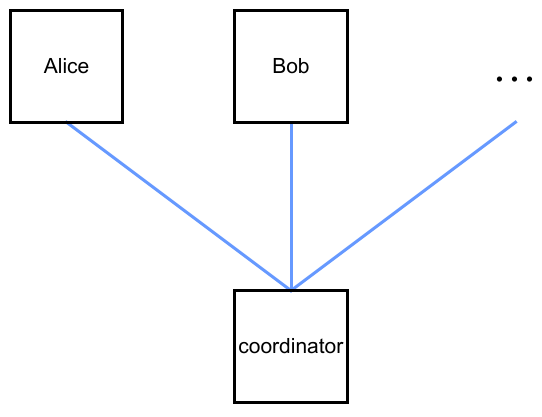}
    ~~~~~~~~
    \includegraphics[width=0.4\linewidth]{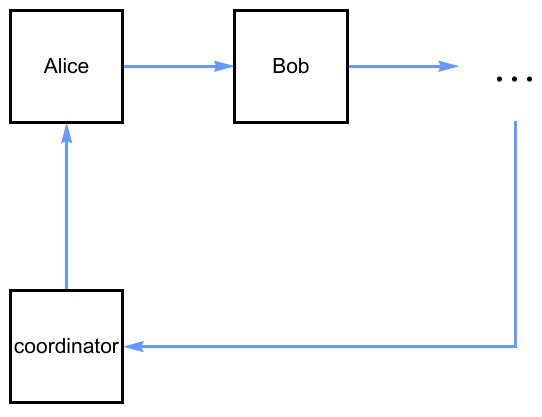}
    \caption{Methods of distributing quantum states.}
    \label{fig:protocols}
\end{figure}

The quantum protocols we discuss require an intermediary who creates, transmits and manipulates quantum superpositions. We call this intermediary a coordinator.

In one approach to quantum trust, a coordinator creates entangled states and sends parts of that state to each participant, who then operate on their portion of the state based on their private information. Participants then return their parts to the coordinator, who may perform additional operations on the full state, which, crucially, does not require any of the participants’ private information. This process may be repeated several times. Finally, the coordinator makes a measurement and announces the result. As a result of the measurement, the state collapses into a definite outcome and all extraneous information in the superposition is irreversibly lost.
This approach distributes quantum operations among several parties~\cite{boschero25}, each of whom can perform operations on a state using their private information.

In another approach, the coordinator creates a known initial state, e.g., all qubits set to zero, and passes the state in sequence to each participant. Each participant updates the state with an operation based on their private information. After all participants have modified the state, the coordinator measures it and announces the result.

Fig.~\ref{fig:protocols} illustrates these protocols: showing a coordinator creating a state that is split among participants and recombined (for the split-and-combine protocol) and a ring (for the chain protocol). 
In the case of voting, these approaches correspond to the `distributed ballot' and `traveling ballot' approaches~\cite{hillery06}. For example, the chain protocol for large groups using classical cryptographic techniques has been implemented by~\cite{sandholm22}.
Other approaches to quantum trust include combinations of these approaches: sharing parts of states and chains\footnote{
The sending or sharing of quantum states used in these protocols could be implemented by quantum teleportation~\cite{bennett93}, physical transport of the qubits representing the variables (maintaining them in superposition), or maintaining the qubits in a location where each person comes to, one at a time, to privately perform their operation on the qubits. 
}.

\section{Examples of Quantum Trust Generators}\label{sect:examples}
This section describes simple examples of using quantum information processing to construct a state from private information and how that information is erased by the state collapse in the final measurement.

\subsection{Determining Preference Compatibility}\label{sect:compatibility}
A prototypical quantum experiment uses a Mach-Zehnder interferometer~\cite{hecht17} which splits a beam of light so that it travels along two paths and then recombines at output ports that contain photon detectors. As a simple example, we now show how we use this interferometer to perform a private group evaluation. 

Suppose Alice prefers either A1 or A2, whereas Bob prefers either B1 or B2. Let's further assume that of these preferences, A1 and B1 are compatible, as are A2 and B2, but not other combinations. 
This compatibility could be for a negotiation, complementary preferences when dividing assets or responsibilities in an organization, or vote preferences, among the examples discussed in Section\ref{sect:maximum} and Section~\ref{sect:applications}. Both Alice and Bob wish to determine whether they have compatible preferences while hiding their actual preferences from others.

\begin{figure}
   \centering
   \includegraphics[width=\linewidth]{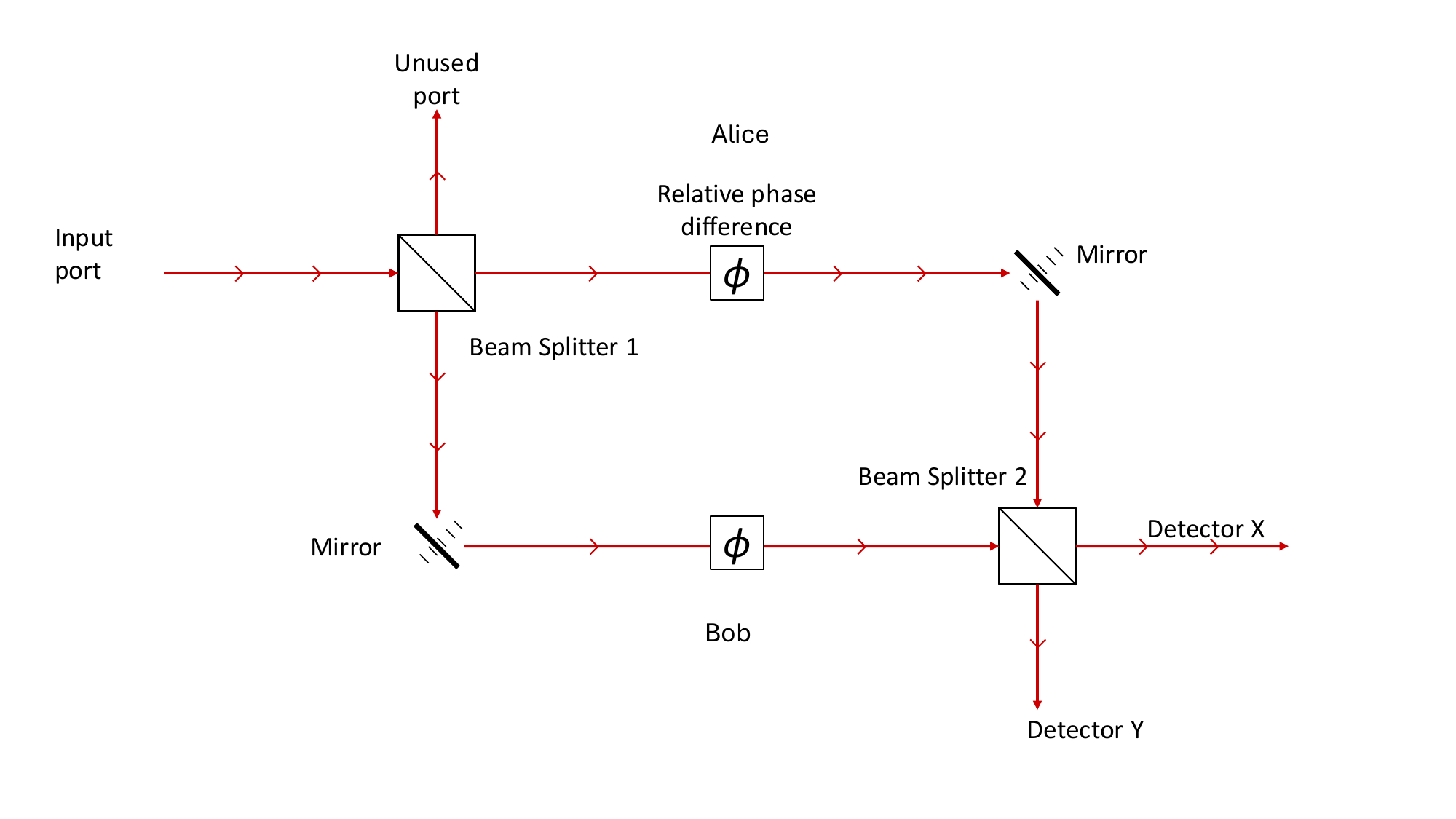}
    \caption{Interferometer for determining preference compatibility.}
    \label{fig:interferometer}
\end{figure}

This can be accomplished using a Mach-Zehnder interferometer, as shown in Fig.~\ref{fig:interferometer}.
The red lines denote the path that light (consisting of photons) entering the Input port takes going through a beam splitter, two mirrors and a final beam splitter that combines the two paths of the photon denoted by the red lines. The two output ports (detectors X and Y) go directly into detectors consisting of photon multipliers.

Alice controls one of the two paths, Bob the other. Each adds a phase, 0 or $\pi$, to their path, based on whether their preference is A1 or A2 and B1 or B2, respectively.

A single photon is sent through the interferometer using the input port and then detected at one of the two output ports, X or Y. The path lengths are arranged so that one detector, X, has constructive interference (leading to increased intensity at the detector) and the other detector, Y, has destructive interference (thus no signal) when neither Alice nor Bob make any change in their path.

If Alice and Bob have compatible preferences, they make the same phase adjustment to their paths, maintaining constructive interference at detector X, which will then produce a signal signifying that a photon has been detected.
If their preferences are incompatible, one of them will introduce a $\pi$ phase shift, leading to destructive interference at detector X, and thus no photon detected, and constructive interference at detector Y, which will produce a signal when the photon is detected.
Thus if they detect the photon at X, they both know their preferences are compatible. If at Y, they are incompatible.

Importantly, this mechanism does not require either Alice or Bob to ever see or directly act on the other person's value.
The wave functions describing the photon have phase information, which would reveal the preferences. However, that wave function collapses upon measurement so their amplitudes are no longer available, thus preventing a third party from determining which phase each person used.

Because this example involves two participants, the outcome allows each participant to infer the other’s value, based on their individual private information that is not available to a third party. E.g., if Alice prefers A1 to A2 and the outcome indicates her preference is compatible with Bob’s, then she knows Bob prefers B1 to B2. Conversely, if the outcome is incompatible, she knows Bob prefers B2 to B1.

An application of this mechanism is a situation where there’s a delay between knowing that there is compatibility (which is revealed to everyone) while Alice and Bob prepare to take action based on that knowledge. In a market context, for example, third parties will know a deal is possible, but without knowing what Alice and Bob will subsequently pick. Thus, a third party can’t take advantage of that upcoming deal, by buying or selling related shares before Alice and Bob do.

\subsection{Digital Approaches to Quantum Trust}\label{sect:digital}

Trust mechanisms that involve complex combinations of participants' information can require computations to combine that information beyond the capabilities of an interferometer. In such cases, the mechanism can use quantum computers. 

To illustrate states and operations used by quantum computers, we give a digital version of the above interferometer procedure for compatibility testing.
We represent the photon as a qubit, a superposition of two paths, represented by states 0 and 1.
The input consists of $\ket{0}$.
The first beam splitter\footnote{The beam splitter performs a Hadamard transform, which corresponds to multiplying the vector representing the initial state, (1,0), corresponding to $\ket{0}$, by the matrix $$H = \frac{1}{\sqrt{2}}\begin{pmatrix} 1 & 1 \\ 1 & -1 \end{pmatrix}$$.} creates a uniform superposition state $\ket{\psi_0}$, represented as a vector:
$$\ket{\psi_0} = \frac{1}{\sqrt{2}}\begin{pmatrix} 1 \\ 1 \end{pmatrix}.$$

Alice operates on the 0 state, corresponding to the upper path in the interferometer, to add a phase, 0 or $\pi$, based on whether their preference is A1 or A2. This corresponds to multiplying the amplitude by +1 or -1, respectively.
Bob acts similarly on the 1 state.
The superposition after these operations, corresponding to the photon just before it reaches the second beam splitter, is
$$ \frac{1}{\sqrt{2}} ( (-1)^a \ket{0} + (-1)^b \ket{1})$$
The second beam splitter applies the same transformation as the first beam splitter, which gives 
$$\frac{1}{2}\begin{pmatrix} (-1)^a + (-1)^b \\ (-1)^a - (-1)^b \end{pmatrix}$$ 
If Alice and Bob made the same phase adjustment, i.e., $a=b$, this state becomes $\pm \ket{0}$.
If Alice and Bob made different phase adjustments, this state becomes $\pm \ket{1}$.
Measurement of the final state thus always gives $\ket{0}$ if Alice and Bob are compatible, and otherwise gives $\ket{1}$. These correspond to the detectors X and Y in the interferometer.

This representation is useful because quantum computers are made of gates acting on inputs consisting of qubits. For example, the result of a Hadamard gate is a superposition whose amplitudes equal the Hadamard matrix multiplying the vector of amplitudes in the input superposition.

\subsection{Determining the Maximum Value}\label{sect:maximum}
One example where quantum computation can hide information is determining the largest value among a group of people. This could be useful for a third party deciding whether an auction or negotiation is worth considering. Moreover, with more than two people, revealing the maximum value won’t tell the others who among them has that value.

Suppose there are $k$ people, each with a value from an ordered set of $n$ distinct values,  $V=\{v_1, \ldots,v_n \}$. These values could be numbers, e.g., the price someone is willing to pay for an item, or an ordinal ranking in response to surveys asking if you ‘strongly disagree’, ‘disagree’, ‘neither agree nor disagree’, ‘agree’, ‘strongly agree’ with a statement.
We wish to determine the maximum of their values without revealing additional information, e.g., each person’s value, beyond what can be inferred from the maximum.

The Coordinator and the people jointly implement a technique to identify the maximum value without revealing individual values via a distributed version of Grover’s algorithm~\cite{grover97}. This contrasts with a centralized algorithm that requires a single party to collect information about the values to determine which, if any, are above a specified minimum value~\cite{durr96}.

For simplicity, we assume the number of values, $n$, is a power of 2, with at least 4 distinct values.
We use several variables, implemented with qubits, for the protocol: 
$x$, which is assigned to a value from the set $V$, 
A variable $r_j$ for person $j$, for $j=1,\ldots,k$.  
And a variable $c$ for the Coordinator.

To start, the Coordinator sets the variable $x$ to a uniform superposition of all values, and the variables $r_1, \ldots, r_k$, and $c$ to a default initial value, which we denote by 0.
The people and Coordinator perform the following set of operations (which we call a `step') $R$ times, where $R$ is the nearest integer to $\pi\sqrt{n}/4$, except $R=1$ when $n=4$. 

A step consists of the following operations:
\begin{enumerate}
\item At the start of the step, the coordinator has all the qubits and $x$ is a superposition of all $n$ values, but not necessarily uniform amplitudes:
\begin{equation}
   \sum_{v} a_v \ket{v}
\end{equation}
where $a_v$ is the amplitude associated with value $v$. Since the Coordinator starts the process with a uniform superposition, for the first step all amplitudes are the same: $a_v = 1/\sqrt{n}$.

\item For each person $j=1,\ldots,k$:
\begin{itemize}
\item  The Coordinator sends the qubits representing $x$ and $r_j$ to that person
\item Person $j$ runs a quantum circuit on the superposition that sets $r_j$ to Less, Equal or Greater according to whether the corresponding value $v$ in the superposition is less than, equal to or greater than that person’s value.
\item Person j returns the qubits for $x$ and $r_j$ to the Coordinator.
\end{itemize}

\item After all people complete their operation, the Coordinator runs a quantum circuit on the superposition that sets variable $c$ to true if the corresponding $r_j$ variables have at least one value set to Equal and no values set to Greater. Otherwise $c$ is false. Since the values in the set $V$ are distinct and ordered, there is exactly one value for which $c=\text{true}$, namely the maximum among the values of all $k$ people.

\item The Coordinator uses an additional variable to flip the sign\footnote{
One way to implement the flip is for the Coordinator to use an additional variable (call it $q$), which is a single qubit, set to the superposition $(\ket{0}-\ket{1})/\sqrt{2}$ and then perform a joint operation on the two qubits $\ket{c,q}$ that gives $\ket{c,q+c}$ where '+' denotes exclusive-or.
} of the amplitude corresponding to the unique value for which $c=\text{true}$.

\item The Coordinator then reverses the computation of $c$, returning it to its original value (e.g., false), and repeats sending the variables to participants, who reverse their evaluations, returning each $r_j $ to its original default value\footnote{This reversal is necessary to allow the interference required to amplify amplitudes of the desired outcome states.}.

\item The Coordinator then operates on the variable $x$ to invert the amplitudes about their mean value~\cite{nielsen00}, so amplitude $a_k$ becomes
	$2 a_\text{avg} - a_k$
where $a_\text{avg}$ is the mean value of all the amplitudes.
This operation has the effect of increasing the amplitude associated with the maximum value while decreasing the others.

This completes one step, giving a superposition with updated amplitudes.
\end{enumerate}

After performing the step $R$ times, the Coordinator measures the value of $x$, obtaining a single value from the set $V$ and declares this value as the maximum\footnote{Grover’s algorithm is probabilistic: it gives the solution with probability near 1 but can occasionally give the wrong answer. The probability of a wrong answer can be made as small as desired by repeating the procedure. Alternatively, the Coordinator could use  modified versions of Grover’s algorithm that always get the solution~\cite{long01,nielsen00}}.

\subsubsection{Example: two people and four possible values}

To illustrate this protocol, suppose Alice and Bob have numbers, $a$ and $b$, drawn from a set of four possible values, and want to determine $\max(a,b)$ without revealing who has the maximum value to third parties\footnote{
The limitation on revealing to just apply to third parties but not the participants is necessary in the case of two people: with only two people, when $\max(a,b)$ is revealed, the person with lower value will know the other person’s value – i.e., the revealed maximum.
}.

We denote the values as $V=\{1,2,3,4\}$.
Suppose Alice has $a=2$ and Bob has $b=3$.

The Coordinator starts with the uniform superposition $(1/2)(\ket{1}+\ket{2}+\ket{3}+\ket{4}) $ and $r_1=0$, $r_2=0$, $c=0$, where we use $c=0$ and $1$ to represent false and true, respectively, as bit values.

We can represent the state of all these variables as a combined superposition over the values of $\ket{x,r_1,r_2,c}$:
$$
 \frac{1}{2} \left( \ket{1,0,0,0} + \ket{2,0,0,0} + \ket{3,0,0,0} + \ket{4,0,0,0}\right)
$$

During the first step, after Alice and Bob set their respective variables the combined superposition of all variables is
$$
 \frac{1}{2} \left( \ket{1,G,G,0} + \ket{2,E,G,0} + \ket{3,L,E,0} + \ket{4,L,L,0}\right)
$$
with $L, E, G$ corresponding to Less, Equal, and Greater, respectively.

The Coordinator uses the variable $c$ to mark the state with at least one Equal and no Greater. In this case, the marked state, where $c$ is set to 1, is the third part of the superposition in this case, giving
$$
 \frac{1}{2} \left( \ket{1,G,G,0} + \ket{2,E,G,0} + \ket{3,L,E,1} + \ket{4,L,L,0}\right)
$$
The Coordinator uses the marked value to flip the amplitude of the marked state, giving
$$
 \frac{1}{2} \left( \ket{1,G,G,0} + \ket{2,E,G,0} - \ket{3,L,E,1} + \ket{4,L,L,0}\right)
$$
Then Alice and Bob reverse their evaluations, after which the Coordinator does as well, giving
 $$
 \frac{1}{2} \left( \ket{1,0,0,0} + \ket{2,0,0,0} - \ket{3,0,0,0} + \ket{4,0,0,0}\right)
 $$
This is the same as the initial superposition except the sign of the third amplitude is flipped.

The amplitudes of the superposition are ½, ½, -½, and ½, so the mean value is ¼.
The Coordinator applies inversion about the mean.
Thus, for instance, the first amplitude becomes $2(1/4)-1/2 = 0$, as do the second and fourth amplitudes.
The third amplitude becomes $2(1/4)-(-1/2)=1$.
Thus after completing one step, the superposition becomes
 $$
 0  \ket{1,0,0,0} + 0 \ket{2,0,0,0} + \ket{3,0,0,0} +  0 \ket{4,0,0,0} = \ket{3,0,0,0}
 $$

For four values, $R=1$, i.e., only one step is required.
Thus the superposition after completing the steps is $\ket{3,0,0,0}$.
Measuring the value of $x$ gives 3, which is the maximum of Alice and Bob’s values. In this case, with 4 values, Grover’s algorithm gives the marked state with certainty.

The Coordinator learns the maximum value but not which of Alice or Bob (or both) have that value: this is because Alice and Bob have reset their variables $r_1$ and $r_2$ to 0, so even if the Coordinator were to measure them, the Coordinator wouldn’t learn how 3 relates to their values (i.e., less, equal or greater).

\subsection{Determining the Maximum Value and Who Has It}\label{sect:maximum and who}

The above protocol finds the maximum of the participants’ values without revealing who has that maximum. Other situations require both the maximum and the identity of who has it, e.g., for an auction to determine both the winning bid and who made that bid.

One method for this situation extends the above protocol for finding the maximum value with an additional variable $y$ that represents the people involved.
The combined variables $x$ and $y$ form a joint superposition of values and people:
$$
\ket{x, y} = \sum_{v,h}  a_{v,h} \ket{v,h}
$$
where the summation variable $v$ ranges over all values in $V$, $h$ ranges over all $k$ people, and $a_{v,h}$ is the associated amplitude.

The protocol proceeds as before, with one change for the Coordinator: When marking states with the variable $c$, the operation is on superpositions of states of the form  $\ket{v,h,r_1,\ldots,r_k}$. The Coordinator marks the state, i.e., sets $c=\text{true}$, where the $r_j$ variables have at least one Equal and no Greater, as in the above protocol, and in addition $r_h = \text{Equal}$, i.e., person $h$ has the maximum value. Thus this marks the unique state with the maximum value and the person who has that value.

Continuing with the rest of the protocol described above gives a final state consisting of values for $x$ and $y$, i.e., a value and a person. This gives both the maximum value and who has it.

\section{Applications of Quantum Trust}\label{sect:applications}
This section describes a variety of situations that could benefit from quantum trust mechanisms.

\subsection{Plausible Deniability}\label{sect:plausible}

Whistleblowers can be an important source for identifying mistakes and misdeeds in organizations, but may be reluctant to reveal their information due to possible retributions~\cite{dyck10}. Quantum trust could thus encourage revelation by not revealing who among the people in the organization acted. For example, the group could want the outcome to be “yes” or “no" depending on whether at least one person complains or not. And if at least one complains, the complainers are not identified.

A simplified version of finding the maximum value, discussed in Section~\ref{sect:maximum}, can provide this outcome: instead of returning the maximum, just announce if the max is 0 (no one complains) or larger than 0 (at least one complaint).

\subsection{Trusted Data Exchanges}

In many situations, multiple parties, made up of both individuals and organizations, having a portion of some relevant data, could benefit from combining it for the benefit of all. Examples include commercial negotiations, sharing medical records stored in different institutions, and scientific collaborations. But in many cases, institutional regulations and the reluctance of individuals to share their data limit these beneficial opportunities.

A concrete example is provided by a group of hospitals wishing to work together to improve the collective quality of healthcare. Each hospital has large amounts of data about its patients, including their demographics, past medical history, lab results, current diagnosis, prescribed treatment and outcomes. This data contains a wealth of information that if shared across the group could mutually benefit all parties by enabling faster diagnosis and effective treatment for similar cases. However, this information contains extremely sensitive and private information both about the patients and the hospitals. Thus, for a variety of reasons (including regulatory ones), sharing this data can be problematic.

It is therefore desirable to design data exchange mechanisms that preserve the privacy of the participants to facilitate mutually beneficial interactions. One approach is a quantum trust mechanism that erases the data used in exchanges while producing the desired outcome~\cite{huberman21}. 

Another example is finding the maximum of participants’ values discussed in Section~\ref{sect:maximum}. This generates trust by erasing the data used in the aggregation process once the goal is achieved. Similar protocols could determine other combinations of their values, such as their sums or averages~\cite{ji19}, while maintaining the privacy of the individual values.

\subsection{Auctions}
\label{sect:auctions}

In an auction, participants with private values for an item submit bids for that item. The auction rules, e.g., 1st price or 2nd price, single bid or iterated bids, determine the outcome: who wins the item and how much they pay for it. In some cases, participants may bid strategically based on knowledge of how others will bid, rather than expressing their true preference for the value of the auctioned item. This knowledge could come from bidders’ behavior in previous similar auctions. In such cases, people may adjust their bids to minimize the consequences of revealing non-winning bids to their competitors in future auctions.
Addressing this issue involves reducing the information revealed in the auction, in particular the bids of losing bidders.

An auction requires both finding the winning bid and who the winner is. Conceptually, this is finding the maximum value among a group of participants and who has that value (see Section~\ref{sect:maximum and who}). More elaborate quantum protocols can handle more involved types of auctions~\cite{hogg07,piotrowski08,shi19}. A quantum-based auction can reveal the winner and the winning bid, while permanently removing all information about other, non-winning bids.

\subsection{Fair Division}
\label{sect:fair}

Fair division involves splitting a set of items among participants who have differing preferences for the items. Criteria for the allocation include each participant receiving an allocation and that everyone thinks their assignment is better than assignments others get, the so-called envy-free allocation. If participants prefer to keep their preferences private, beyond what can be inferred from the allocation, the process must include a trust mechanism.

Fair division provides an application of the compatibility comparison mechanism of Section~\ref{sect:compatibility}. For example, Alice and Bob want to divide a square cake: Alice prefers either the top (A1) or left half (A2) and Bob prefers either the bottom (B1) or right half (B2). So A1 \& B1 are compatible (i.e., both can get that preference) as are A2 \& B2, but not, e.g, A1 \& B2. If they determine that their preferences are compatible, they have a fair division whose details remain private to them.

More generally, consider n participants who want to find an assignment of n items, perhaps with a constraint on the total cost. For example, roommates renting a house need to decide who gets each bedroom and how to split the rent~\cite{su99}.

One approach is for each participant to submit a bid on each item. The highest bid for an item goes to that participant, who is removed from consideration. This repeats with the remaining participants until everyone has an assigned item. If total payments are specified, then these payments are constrained so the total equals that value, which could allow some payments to be negative, i.e., one roommate receives payments from the others to pick a room that the others don’t like.

The final assignments are revealed, so everyone learns who got which item. As in a privacy-preserving auction (discussed in Section~\ref{sect:auctions}), the non-winning bids are not revealed.

This trust mechanism could usefully encourage participants to accurately express their preferences in situations where they prefer them to remain private. For example, participants may prefer not to reveal preferences relating to who is assigned to other rooms, e.g., becoming neighbors. Moreover, keeping those preferences private could reduce opportunities for others to game the system if the allocation is ever repeated, such as when one roommate moves out and another joins the group.

\subsection{The Wisdom of Crowds}

The wisdom of crowds~\cite{rheingold02} is the notion that gathering information from many people can lead to better results than relying on a single individual. Thus a mechanism that aggregates private information to form estimates, will perform, on average, better than that of the individual’s estimates~\cite{hogg93}.

A problem arises when people prefer not to reveal their private information, either because of privacy concerns or fear that it could lead to negative attitudes on the part of others. Thus the need for trust mechanisms that can encourage participation by ensuring that information is not revealed. Cryptographic methods can help~\cite{hogg00} provided the keys are not revealed.

But quantum trust can provide this by revealing the aggregated outcome without keeping any record of the individuals’ information used to determine that aggregate.

\subsubsection{Eliciting Confidence Estimates to Improve the Wisdom of Crowds}

If people vary in how confident they are in their information and they know (or at least have a rough idea of) their confidence, a mechanism that elicits both their information and how confident they are in it can weight the use of individual information by its estimated probability.
Revealing this information can be encouraged by a scoring mechanism that gives the highest expected value to a truthful report of both the answer and its confidence, such as the Brier scoring~\cite{brier50}.
Using confidence information can be better than using a majority vote of their choices, which equally weights those with high and low confidence.

However, if people are reluctant to share their confidence estimates it could inhibit their use if those estimates become, or could become, public. E.g., people who report low confidence think they may be removed from the team for subsequent queries, even though they might have more expertise on later queries. By using confidence estimates but not revealing them, quantum trust can avoid this problem.

\subsubsection{Correlated Information in the Wisdom of Crowds}

While the wisdom of crowds can improve outcomes, there are situations where simply aggregating the values is not always accurate. For example, the presence of public information, that is, information that is commonly known to multiple individuals in the group, can introduce strong correlations in the knowledge possessed by members of the group. When information is correlated, treating each person’s input as independent can distort the performance of the group. In particular, if participants all know they have information about the query from the same source, that information should be treated as a single response rather than multiple independent responses for aggregation.

One approach to mitigate correlation issues in data aggregation is using classical mechanisms that can reveal not just a person’s opinion, but also what they think the group’s average opinion is~\cite{chen04,prelec04}. Notice that quantum mechanisms could also use these methods.

More generally, if members of some subsets of the crowd know each other well enough to know how much they share the same information or opinions, it would help the aggregation to take that into account. In this case, people may be reluctant not only to reveal their own information, but even more so to reveal what they know about others.

Quantum aggregation methods can allow subsets of participants to build correlations into the superposition, thereby adjusting the aggregated outcome without revealing that knowledge of correlations. In particular, quantum states can encode more correlation than is possible classically~\cite{bell64}. Though there are limits to the correlations that can be exploited~\cite{oppenheim10}, this additional correlation might give an extra advantage to quantum in some cases.

\subsubsection{Prediction Markets}
\label{sect:prediction}
Markets aggregate choices of buyers and sellers to arrive at prices for various goods. Market price discovery provides an approach to elicit information from the wisdom of crowds. This leads to prediction markets~\cite{williams11} where participants take financial positions on the future outcome of specific questions. Giving participants a financial stake in the outcome incentivizes them to truthfully apply information they have in the market, thereby driving the price toward the crowd estimate of the outcome probability.

Prediction markets can cover a wide range of questions. In some cases, participants may be reluctant to participate if their specific bets become public. One example is using prediction markets to encourage whistleblowers (discussed in Section~\ref{sect:plausible}), to reveal information indirectly through price movements.

Quantum mechanisms can allow privacy-preserving prediction markets by determining market prices without revealing the individual bets that produced the price. This is analogous to quantum auctions which keep non-winning bids private while revealing the winner and winning bid (see Section~\ref{sect:auctions}).

The extent to which such privacy-preserving prediction markets would be useful depends on the tradeoff between expanding the information included in the market by encouraging otherwise reluctant people to participate, vs. privacy reducing the ability to audit the market outcome, potentially making it harder to detect manipulation of outcome measurements used to determine whether a prediction occurred~\cite{economist26a}.

In addition to aggregating information, prediction markets require a method to pay individuals based on their activity in the market. Thus, public payments systems could identify participants and their bids, at least in aggregate, in a prediction market for a particular question. The payment after the market closes may reveal enough to make participants reluctant to participate even with quantum trust hiding bids during market trading.
One approach to address this issue resorts to using anonymous payments to connect the outcome of a quantum-based prediction market mechanism and the payments~\cite{chaum90}. This issue also arises in ensuring participants follow through with commitments in public goods provisioning (see Section~\ref{sect:public}).

\subsection{Voting}
\label{sect:voting}

Voting is a common approach to elicit preferences for group decisions. In spite of its widespread use, it can lead to problems which are well known and analyzed in the literature on voting. In all these cases secrecy is an important issue, both because people worry about the consequences of voting against the majority, and also because in some cases outsiders pay voters to vote for specific choices.
While secret ballots avoid those problems, quantum protocols for voting can further increase trust by permanently deleting any connection between who the voter is and how they vote. This is particularly useful in the case of mail-in voting, where both the vote and the name are connected so that it can be verified the person is registered to vote and only does so once.

A simple case of applying quantum trust to separate the voter from vote is an application of the compatibility comparison discussed in Section~\ref{sect:compatibility}. Consider a two-person committee vote, where ``compatible'' preference means a motion passes, otherwise fails. Using the quantum trust mechanism we discussed, a third-party seeing the outcome of the vote would not be able to discover the individual preferences. This is an example of how quantum trust can separate who the voter is from how they vote for any number of voters~\cite{hillery06,vaccaro07}.

A different set of problems appear when a group decides among multiple choices and there are repeated votes on similar decisions. To encourage consensus outcomes, methods, such as Borda or Ranked-choice voting, ask voters to reveal their full preference ranking of the choices. Unfortunately, revealing preferences can enable subtle manipulation of the outcomes via suitably ordering a sequence of votes or amendments presented to the voters~\cite[chapter 4]{saari01}.

For instance, in pairwise-vote sequences, the order of the votes can determine the winner if preferences aren’t transitive. For example, when preferences among three choices produce a cycle (e.g., A beats B, B beats C, C beats A), whoever sets the agenda can engineer any of the three as the final winner by choosing which pair goes first~\cite{saari00}

Limiting this manipulation requires reducing the preference information available from a sequence of related votes. This can be achieved by declaring which choice won, but not by how much. E.g., learning that a majority of the group prefers A to B, but not by how much. Quantum protocols can achieve this by giving the vote outcomes while destroying the information about the number of votes for each choice.
This removes the detailed tally of preferences, hence reducing the accuracy with which a manipulator can order votes to achieve a desired outcome. This mechanism is analogous to the millionaires' problem, which finds who has the maximum value without revealing that value, as discussed in Section~\ref{sect:negotiations}. When applied to voting, the values are the numbers of votes associated with the choices rather than the wealth associated with people.

\subsection{Public Goods}
\label{sect:public}

There are many instances when a public good is provisioned by members of a group rather than a higher authority or institution. This is a well-studied problem where the focus is on the social dilemma of contributing or not to a given good, thus leading to the possibility of free riding on the effort of others~\cite{hardin68}.

In addition to incentives for contributing, there may be privacy concerns: people may choose to keep their choice private so as not to incur the negative reaction of those who decided to contribute. This would be the case, for example, if a donor to a public good prefers to remain anonymous, and when people decide to join an effort (voting for an unfair clause, for example) when the majority has chosen to abstain. Thus the need to have a quantum protocol that makes it possible for the donor to remain anonymous. This is analogous to finding the maximum without revealing who has that maximum in Section~\ref{sect:maximum}.

Privacy concerns appear in other settings, such as an “expression of interest” scenario, where potential donors are asked whether (or how much) they wish to donate, so that the Coordinator can determine if the total amount pledged is sufficient. If it is, the donors make their donations (presumably becoming public – unless they use an additional privacy method, such as anonymous cryptocoins). Otherwise, the people who said they would donate remain private. In this expression of interest scenario, the privacy concern is to not reveal you’re willing to donate unless the project gets enough donations to go forward.

Quantum mechanisms can alter the incentive structure of public goods games to improve outcomes~\cite{chen02,huberman03} as well as hide individual choices beyond what can be inferred from the measured outcome.
For example, in a quantum version of the prisoner dilemma~\cite{huberman03}, the incentive structure can encourage cooperation by entangling participants' choices.

Exploiting the improved incentive structure requires connecting the measured outcome of the quantum public goods mechanism, e.g., a “cooperate” decision for a participant, to the actual action they perform for the public good, e.g., donating to it. This could be done by participants pre-authorizing connection of their bank accounts to the quantum measurement so participants are committed to their decisions.
Privacy can be preserved using anonymous payments, as discussed in Section~\ref{sect:prediction}. This enables quantum public-good mechanisms to both improve incentives and trust.

\subsection{Negotiations}
\label{sect:negotiations}

In many negotiations, participants don’t want to reveal their best offer because the others could use that against them. But hiding that information could also mean that they don’t find a mutually acceptable outcome even though there is one that may meet all the best offers. In this situation, the parties could use a trusted intermediary, revealing their offers to that party who then tells them there is an opportunity for success, without revealing the offers. An example is negotiations to establish borders between two countries. In this case a third party is the one mediating the negotiation, and it is in the interest of both parties that the third party does not learn their preferences, as they could leak.

Another example of how to discover if a negotiation is feasible between two parties is exemplified by the so-called millionaires' problem. Here two millionaires want to find out which of them is richer without revealing their actual wealth to each other, or to anyone else. In the context of negotiating a sale, instead of comparing wealth, they use their maximum bid (for buyer) and minimum ask (for seller); if they find the buyer is “richer” than the seller, that means the buyer is willing to pay more than the seller is willing to accept. Hence, there is room for negotiation.
If the participants credibly view this as a one-shot negotiation, where there won’t be an opportunity to try again, each participant would have an incentive to correctly indicate their best offer\footnote{
If the negotiation may be repeated, people may be tempted to game the protocol by proposing a worse offer than they would accept, to see if there is still room for negotiation. If so, they would know there is some bargain that allows their worse offer. This involves a risk of finding there is no match with the hope that the other party would let you try again, when you could submit a higher bid.
}.

Quantum mechanisms can address this privacy concern by revealing whether there is overlap between the two parties, and then erasing the details of the offers. This mechanism generalizes the two-participant example described in Section~\ref{sect:compatibility}. Such generalizations include quantum mechanisms for the millionaires' problem~\cite{jia11,he13}.

The possible outcomes of a negotiation are often ill-defined. This poses a limitation on the use of a quantum mechanism, since a protocol for revealing whether or not there is room for a bargain requires precise offers that a computer could definitely evaluate. This is similar to the issue of determining when smart contracts or prediction market bets are satisfied~\cite{bai18,park20,xu24,economist26a}.

Thus, this procedure would only be applicable to those parts of a negotiation whose terms are specified well enough to give a definite ‘yes or no’ comparison or numerical value, rather than requiring judgment of ambiguous cases. Concrete proposals are transmitted through a trusted intermediary, and yet constant leaks undermine the achievement of a satisfactory outcome for both parties. The quantum protocol could serve as a ``trust co-processor'' to help with those parts of the negotiation that cover specific sets of terms, where outcomes are clearly defined. This could be part of a larger overall negotiation where parties may propose new options.

\subsection{Disaggregated Group Preferences}
\label{sect:disaggregated}

The applications discussed above don’t reveal participants’ private information while determining an aggregate property of the group, e.g., the winning bid in an auction.

Alternatively, the protocol could arrange to reveal some information about individual preferences. That allows participants to find side agreements with specific individuals based on their preferences, i.e., as revealed by a person’s votes on several related issues, thereby revealing combinations of incentives to offer to get their vote on other issues. Or such information could aid formation of coalitions as part of the overall process.

A quantum approach to using joint preferences of subgroups of participants is for each subgroup to jointly manipulate the part of the quantum state assigned to them. In effect, each subgroup acts as a single participant in the overall mechanism. In the simplest such case, each member of the subgroup learns the information of the others as they jointly determine the appropriate quantum operation. 

Alternatively, if the subgroup’s choice only depends on evaluating a combination of each participants’ private information, e.g., the average value, the subgroup could use a separate quantum trust mechanism to determine that combination without revealing each participant’s private information even within the subgroup.
An example is the blind millionaires' problem where a group of people split into two subgroups and want to know which subgroup has the larger total wealth without revealing additional information, either between or within groups. This approach generalizes to marketing and opinion surveys of subgroups while preserving the privacy of individuals’ information. Quantum mechanisms can determine this outcome while providing privacy~\cite{yao23}.

\section{Evaluating Quantum Trust}\label{sect:evaluating}
The superposition used in the quantum trust mechanisms described here is permanently destroyed after measurement. An important question is quantifying the benefit of this capability and how it depends on the participants’ preferences. This can identify situations where quantum trust can be helpful.

One approach to evaluating mechanisms is to experimentally test them, e.g., in situations like those described in Section~\ref{sect:applications}. This involves identifying the potential benefit to outcomes from ensuring information remains protected and practical issues of ensuring participants understand the information protection well enough to include it in their decisions.

Quantum hardware is not yet able to reliably perform the operations on many qubits used in the trust protocols. Instead, simulating a quantum mechanism in a laboratory setting can determine how it alters behavior, such as for auctions~\cite{chen08}.

Another approach, which we focus on in this section, is an evaluation of idealized rational agents. This can identify potential gains from the trust mechanism based on the assumed utilities of those agents. We provide a high level overview of this approach for evaluating how quantum trust alters incentive structures and the resulting outcomes for group decisions.

The primary role of quantum trust is to increase confidence that information used to determine the outcome is permanently destroyed after the outcome’s announcement. Thus the benefit depends on
\begin{enumerate}
    \item How significantly this confidence affects participants’ choices to truthfully utilize relevant information they possess, and
    \item How much incorporating truthful information improves the group’s outcome, both immediately and in future situations with similar incentives for the participants
\end{enumerate}

\subsection{Utility function formulation}

Instead of deriving a benefit from using a specific application, e.g., from auctions or votes, consider an abstract setting: a utility function for two or more choices that depends on the value of each choice to the person and uncertainty of whether that person’s preferences will be revealed. Revealing the private information incurs a cost for that person, e.g., allowing others to exploit that knowledge against them at some later time. Such a formulation describes a problem of collective action: when participants don’t trust the security of the procedure, they tend to defect, either by distorting the information they reveal or by not participating.

Formally, people can have, say, two choices, one with high utility if they are certain that information won’t leak, and another with lower utility they will nevertheless prefer if they think information leakage is likely.

A utility with the following features incorporates this trust scenario:
\begin{enumerate}
    \item With large uncertainty in whether information will be revealed, a lower value option has higher utility than a higher value option
    \item Choosing the lower value option not only harms the individual (getting a lower-value choice) but also reduces the utility of others by reducing their trust (or, equivalently, increasing their perception of uncertainty of keeping their info private)
    \item Thus large uncertainty can lead to poor outcomes for the group as a whole, not just for individuals
\end{enumerate}
The effect of this uncertainty is determined by a parameter: a large value means revealing private information has a large effect on utility.

The task for this formulation is identifying how group performance varies with the uncertainty parameter. One approach focuses on rational-agent steady-state behaviors, e.g., Nash equilibria. Another examines dynamics: behavior over time as individuals react to the behavior of others. Instead of gradual reduction in performance as the uncertainty parameter grows, in some situations for large groups and near some values of uncertainty, small changes in the uncertainty of whether information will be revealed can lead to large, abrupt changes in group performance, analogous to phase transitions in physical or computational~\cite{hogg87} systems.

Of particular relevance are cases where the threshold for abrupt transition occurs between the level of trust associated with classical methods (e.g., escrow or crypto) and the higher level of security provided by quantum trust. This transition would be particularly useful whenever there is enough suspicion of the non-trustworthiness of the security to make collective action impossible. In such cases, quantum trust could improve trust enough to switch from non-cooperative to cooperative behavior, giving large benefits.

\subsubsection{Single-step scenario}

A utility-based evaluation applies in scenarios where a single group decision is affected by trust, even if participants may not expect to face another choice involving those preferences. E.g., via a concern over damage to their reputations if the information is revealed. To model such cases, there is a cost to revealed information and the utility depends on the single event of participants’ uncertainty of whether their information is revealed.

\subsubsection{Multi-step scenario}

Mechanisms that reduce uncertainty associated with individual perception of risk can lead to a wide range of dynamic behaviors over an extended period of time, as in a study of computational agents choosing between two resources as a function of the uncertainty~\cite{kephart89}. The temporal aspect is especially relevant for trust scenarios where the concern about information leakage involves consequences in future interactions (e.g., iterated voting or auctions).

In particular, this analysis identifies the significance of delays in determining collective dynamics. Delays could arise, for example, if participants evaluate outcomes for a period of time between repeated rounds of a game, and receive information during that evaluation, e.g., indicating someone else learned of the private information because of inadequate trust (e.g., a hacker stole cryptographic keys, or a legal case compelled discovery). In such cases, quantum trust could prevent the instability due to reacting to delays in revealed information.

Concern over revealing information is particularly relevant for iterated scenarios where a group of people make similar collective decisions repeatedly. In this case, the main concern is that information a participant reveals at one iteration could be used against them in a later iteration. Examples include the potential for manipulating vote outcomes after learning people’s preferences from prior votes on similar topics (see Section~\ref{sect:voting}.and revealing cost structure in repeated auctions for similar assets (see Section~\ref{sect:auctions}).

Revealing info on preferences in early situations allows manipulation later. Knowing this, people strategically alter their choices in early situations to reveal less about their preferences; which can lead the group to less optimal choices because individual contributions (e.g., bids or votes) don’t reflect their true preferences. Identifying utilities that lead to such outcomes, e.g., poor Nash equilibria, and how that depends on the degree of trust in information hiding, is an interesting direction for future work in incentive mechanism design.

\subsection{Benefits of Quantum Trust to Outsiders}

The applications we present focus on the benefit of quantum trust to the people using these mechanisms. The utility-based approach described above can evaluate that benefit. In addition, quantum trust can also  provide a broader benefit to those not directly involved. This is because many social and economic interactions depend on not only what people know, but also what they think others know, including their knowledge of others, i.e., common knowledge~\cite{chen04,pinker25}.

Common knowledge is often discussed in terms of logic puzzles, e.g., people with different color hats who each only sees the color of other people’s hats, not their own, and try to identify their own hat’s color. But this applies more broadly. For instance, people may act in ways that counteract what we think others are thinking, doing or voting for, rather than express our own preferences. For example, if people think their preferences are unpopular and knowledge of those preferences could lead to social exclusion. If a quantum hiding protocol were in place, people would have stronger motivations to express their preferences, rather than acting strategically and sacrificing the utility that would result from countering others actions.

For example, suppose several companies are competing to purchase an asset, e.g., an oil exploration license. While determining whether there is scope for negotiation, revealing the bids, in addition to knowing who is most interested, could show others that the current market price of the target is either significantly higher or lower than those bids. Although the negotiation may not be successful, common knowledge that others know this information could lead others to decide they should buy or sell that asset in anticipation of the possibility of a successful negotiation. This could become a self-fulfilling prophecy that prompts people to act because they fear others will act before they do.
Bank runs in the absence of government-backed insurance are an example of the distortions created by common knowledge.

As discussed above, quantum trust could reveal who has the higher bids, helping narrow the negotiation to the most interested parties, without revealing the amount of the bids. Thus, to the extent people trust the mechanism, everyone could be confident that no one knows (or ever will know) the information lost when the wavefunction collapses. This removes the common knowledge that could lead to panic buying or selling. This illustrates how quantum mechanisms could be useful beyond just those directly involved since others could react to information revealed by the mechanism.

\section{Comparison with Other Trust Mechanisms}\label{sect:comparison}

Quantum trust mechanisms add to existing conventional approaches, which include reducing the use of private information (``you have less exposed information to exploit''), incentive design (``you don’t want to cheat'' due to loss of reputation or legal sanction if you get caught) and mechanisms that hide information via intermediaries or encryption (``you can’t cheat'').
This section summarizes these conventional mechanisms and contrasts them with quantum trust.

An example of reducing revealed information is a 2nd-price auction in which the highest bidder wins but pays the second-highest bid. This avoids the concern about revealing bidders’ true values when using a first-price auction, where the winner pays their bid even if no one else bids close to that value. The “winner’s curse” is an example.

Such adjustments can work well if there are alternatives to obtain the desired outcome (in this case, the winning bidder). However, finding such alternatives may be difficult or impossible.
Moreover, such alternatives can themselves introduce information problems. For example, if the actual bid of the winner of a 2nd-price auction becomes public, people may interpret the winner's higher bid as meaning that the winner should have paid more than the 2nd-price bid. This could raise concerns that the auctioneer did not capture the full value of the auction if these people do not realize that the bidder would have bid lower in the counterfactual case of a 1st-price auction.

A common approach to keeping information private is for participants to use a neutral intermediary, such as an escrow agent. If an escrow agent values future business, having a reputation for hiding and destroying information as promised is valuable. This could work provided others can verify promises to support establishing and maintaining a strong reputation. However, a promise to destroy information afterwards is difficult to monitor, and even if well-intentioned, there could be inadvertent copies of the information, such as in digital backups. Thus reputation mechanisms have limited ability to substitute for a quantum trust mechanism.

A technical alternative to keep information private is classical homomorphic encryption. It provides the outcome without revealing the information used to determine that outcome. For instance, cryptographic methods can protect information in auctions~\cite{naor99}.

While encryption relies on the computational hardness of cracking the code, its weakness is its reliance on keys which might be hacked, accidentally revealed, or obtained by a court order. By contrast, with quantum trust where, after the protocol is complete, the wavefunction collapse means the alternate choices encoded in superposition are no longer available.

Furthermore, cryptographic techniques often rely on random values generated computationally. These are called pseudo-random values due to the deterministic nature of the underlying algorithms. In many cases, pseudo-random values are sufficient, but sometimes have exploitable patterns~\cite{khovratovich25}. Quantum state collapse, by contrast, is a fully random physical process.

A benefit of quantum trust compared to escrow or encryption is the amount of confidence it generates: in a repeated scenario, how confident are people that protected information from the first round of the mechanism won’t be revealed later: e.g., an escrow agent compelled to release the info or the cryptographic keys are discovered, if they aren’t erased immediately after use.

In addition to these general classical approaches to trust in maintaining private information, there are specific approaches for the examples we discuss. We conclude this section with illustrations and their limitations.

A classical alternative to our interferometer example is for Alice and Bob to flip two-way switches with parallel wires between them. After Alice and Bob select their switch positions, the Coordinator flips a switch connecting the parallel circuit to power. If Alice and Bob both set their switches the same way, current flows, and a light turns on. Otherwise it does not. Thus the light on or off indicates whether they have compatible preferences, analogous to the outcome of the interferometer.
However, unlike the interferometer, a third-party could learn which switch choices they make when the light goes on by monitoring for current in one or the other of the two parallel wires, e.g., from the heat or  magnetic field it creates, which can be detected without affecting the current.
By contrast, any attempt to measure which path a photon takes in an interferometer destroys the interference and can be detected.

\begin{figure}
    \centering
    \includegraphics[width=0.7\linewidth]{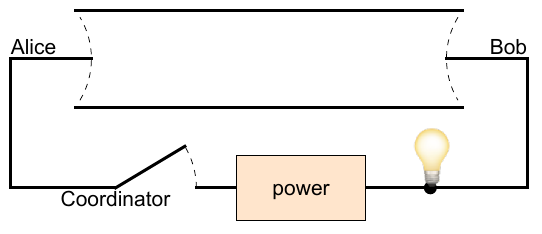}
    \caption{Using parallel wires to determine whether Alice and Bob have compatible preferences.}
    \label{fig:parallel}
\end{figure}

For the computational) examples we discuss, e.g., finding the maximum of participants’ values, a classical computer could perform the same calculation, iterating over the possibilities sequentially rather than all at once in superposition. The vulnerability of this procedure lies in the fact that a third-party could then monitor the variables in the computer’s memory to determine the choices made.

\section{Discussion}\label{sect:discussion}

\subsection{Security scenarios}

Our focus is on cases where participants trust others to follow the quantum protocols we discussed, the so-called ``honest but curious'' scenario. This includes trust that the quantum states are prepared according to the protocol, e.g., perhaps with the quantum states provided by a trusted neutral party, e.g., a utility, analogous to trusting the electricity or telephone company. In this scenario, participants’ main concern is that others might gain access to their private information, possibly after the protocol is completed if records remain.

A more challenging scenario is one where people don’t necessarily trust the participants to act according to the protocol. In the quantum case, this includes the Coordinator creating a different quantum state, possibly with additional entanglements, than the one called for in the protocol. In such ``malicious'' scenarios where participants may deliberately choose to deviate from the protocol, additional mechanisms must allow participants to verify others are following the protocol. An example for auctions is~\cite{guha08}.
Another example is the blind millionaires' problem discussed in Section~\ref{sect:disaggregated} without requiring an honest third party~\cite{du24}.

This issue of honest vs manipulative participants also arises in other trust methods, e.g., escrow and zero-knowledge transactions to test (with some probability) whether the other party is correctly implementing agreed protocol without revealing choices made or if and when they are checked.

\subsection{Implementing Quantum Trust Mechanisms}

There are several implementation challenges for quantum trust. This section describes three types: those relating to the protocol, computational efficiency, and hardware enablement.

Unless a superposition has all amplitudes in a single state, the outcome of a quantum measurement is probabilistic. This contrasts with the deterministic outcomes of classical methods that determine, e.g., the outcome of a committee vote or the winner and winning price of an auction. For example, while Grover’s search and quantum optimization can be arranged to give a high probability for the desired answer, it is not always 100\% correct.
Even when the protocol can be modified to give deterministic outcomes~\cite{long01} in ideal quantum circuits, hardware implementations will have some error with respect to the ideal computation, even with the development of fault tolerance.

Probabilistic outcomes and hardware errors mean quantum protocols are likely to have some errors. Thus the applications will have to tolerate some amount of error. One approach to minimizing this problem is to use multiple rounds to reduce the probability of incorrect outcomes. On the other hand, in some cases, a small amount of randomization can improve the incentive structure of the trust mechanism. One example is fair division (discussed in Section~\ref{sect:fair}), where randomization can improve incentives to bid truthfully~\cite{dufton11}.

The protocols we describe illustrate how information and operations can be distributed among participants. These protocols do not focus on computational efficiency, which is not a major limitation for mechanisms involving small groups of participants. Moreover, the simpler, less efficient mechanisms are easier for participants to understand, thus improving their confidence that their information is protected. In applications to large groups, efficiency could be important, leading to the design and use of protocols that make more efficient use of quantum systems, thereby requiring fewer qubits or operations, and be easier to implement. See, for example~\cite{marcellino26,laurentpuig26}

The quantum protocols described as abstract algorithms must be implemented in hardware. There are two aspects to this. First the availability of computational hardware that implements these protocols, and second the availability to connect the participants in a quantum secure fashion. While the first still depends on the development of quantum computation, long secure links that transmit qubits are becoming widespread, which allows connecting cities with both satellites and fiber optic cable carrying secure qubits~\cite{wang22,liao17}.

\section{Conclusion}\label{sect:conclusion}

This paper describes trust mechanisms based on the physical properties of quantum systems. The key ingredient is quantum erasure: encoding and computing with information in superpositions which is irretrievably lost upon measurement at the end of the process.

Conventional trust mechanisms provide some level of protection. In cases where conventional mechanisms may be adequate, quantum trust provides an incremental improvement. But in cases where classical methods are not trustworthy, group decisions suffer from hesitancy to truthfully use information or even to participate. In those cases, quantum trust could enable those scenarios, or improve outcomes by encouraging participants to fully use their private information.

An important direction for future work is finding useful scenarios where the superior information hiding ability of quantum trust increases participation and improves outcomes of group actions. Another direction is identifying new types of group interactions enabled by the availability of quantum information erasure.

\bibliography{quantum-trust-references}
\bibliographystyle{plain}

\end{document}